\documentclass[aps,pre,twocolumn]{revtex4-2}
\usepackage[pdftex]{graphicx} 
\usepackage{amsfonts}
\usepackage{amsmath}
\usepackage{color,array, multirow}

\usepackage{physics}
\usepackage{mathtools}
\usepackage{url}
\usepackage[pdftex, bookmarkstype=toc, colorlinks=true, pdfborder={0 0 0}, bookmarks=true, bookmarksnumbered=true, linkcolor=blue, citecolor=blue, urlcolor=blue]{hyperref}
\usepackage{comment}
\usepackage{here}

\renewcommand{\th}{\mathrm{th}}
\renewcommand{\c}{\mathrm{c}}
\newcommand{\uc}{\mathrm{uc}}
\newcommand{\uni}{\mathrm{uni}}
\newcommand{\KL}{\mathrm{KL}}

\begin{document}

\title{Earthquake magnitude clustering revealed by information gain}

\author{Shuta Mikami}
\email{mikami@neq.ess.sci.osaka-u.ac.jp}  

\author{Takahiro Hatano}

\affiliation{Department of Earth and Space Science, Graduate School of Science, The University of Osaka, Osaka 560-0043, Japan}

\date{\today}

\begin{abstract}
Quantifying spatiotemporal and magnitude correlations in seismicity is central to understanding earthquake physics. While spatiotemporal clustering is well established, magnitude clustering remains unresolved. If present, magnitude clustering would provide new insights into earthquake physics and forecasting. In this Letter, we establish and quantify magnitude clustering using the Kullback--Leibler divergence in catalogs spanning ordinary seismicity and earthquake swarms from different tectonic regions: Southern California, Hakone, Wakayama, and Campi Flegrei. We find that magnitude clustering carries a small but finite information gain beyond the Gutenberg--Richter law. In particular, large earthquakes yield greater information gain about the magnitude of the next event. We further confirm the same behavior for seismicity in a physical model. Our findings suggest that magnitude clustering has implications for earthquake risk assessment.
\end{abstract}

\maketitle

{\textit{Introduction.--}}
Earthquakes involve complex physical processes spanning a wide range of spatial and temporal scales \cite{Scholz}, making physics-based forecasting challenging. Nevertheless, robust statistical laws, such as the Gutenberg--Richter (GR) law \cite{Gutenberg1956} and the Omori law \cite{Utsu1995}, are observed and provide important constraints on earthquake dynamics.

Based on the GR and the Omori laws, the Epidemic-Type Aftershock Sequence (ETAS) model \cite{Ogata1988} has been proposed as a statistical framework for seismicity. The model assumes an inhomogeneous Poisson process and describes the expected rate of earthquakes, and is widely used for short-term aftershock forecasting. Importantly, the ETAS model assumes that the magnitude of each event is independently and identically distributed (i.i.d.) according to the GR law.

Contrary to the i.i.d. assumption for magnitudes, statistically significant correlations between consecutive magnitudes, termed magnitude clustering, have been reported \cite{Lippiello2008, Lippiello2012, Xiong2023, Lippiello2024}. This has been observed in natural, induced (such as hydraulic fracturing and wastewater disposal) \cite{Maghsoudi2016, Xiong2023}, and laboratory seismicity (acoustic emissions) \cite{Xiong2023, Khajehdehi2024}.

However, apparent magnitude clustering may arise from catalog incompleteness. Small earthquakes immediately following large ones are more likely to be undetected. As a result, consecutive large events appear more frequently. This artifact is called short-term aftershock incompleteness (STAI) \cite{Davidsen2011, Davidsen2012, Petrillo2023, Taroni2024}. Validating magnitude clustering thus requires removing STAI.

Even after careful correction, however, the predictive value of magnitude clustering remains unclear. Quantifying the information gain associated with the previous magnitude is therefore crucial. This approach may enable extension of the standard ETAS model to incorporate magnitude correlations and enhance forecasts of large earthquakes \cite{Nandan2019, Nandan2022}.

In this Letter, we quantify magnitude clustering and the associated information gain across several catalogs, where STAI is absent or carefully corrected. We demonstrate magnitude clustering through conditional $b$-values and cumulative distributions. Then, using the Kullback--Leibler (KL) divergence, we quantify the information gain from magnitude clustering relative to the GR law. We further analyze synthetic seismicity generated by a physical model and compare it with natural seismicity.

{\textit{Methods of catalog analysis.--}}
We analyze several earthquake catalogs encompassing different types of seismicity. Particular attention is given to earthquake swarms, which often occur episodically in volcanic regions \cite{Horalek2021}. Unlike ordinary seismicity, swarms lack clear mainshock-aftershock structure, and therefore STAI is expected to be minor. We examine swarm activity using Hakone, Wakayama, and Campi Flegrei (CF) catalogs. Hakone \cite{Yukutake2015} and CF \cite{CF, Giudicepietro2025} swarms are volcanically driven and non-stationary, whereas Wakayama swarms are non-volcanic and stationary \cite{JMA, Nakajima2023}. We further analyze the relocated catalog for Southern California (SC) \cite{Hauksson2012, SCEDC} that contains ordinary earthquakes with mainshock-aftershocks sequences. Catalog details are provided in the Supplemental Material \cite{SM}.

In all four catalogs, the threshold magnitude $m_{\mathrm{th}}$ is chosen above the completeness magnitude \cite{Woessner2005}, and only events with $m \ge m_{\mathrm{th}}$ are considered. Because the qualitative behavior is insensitive to the choice of threshold magnitude, we focus below on the results obtained with the following thresholds: $m_{\th} = 2.0$ for SC, $m_{\th} = 0.5$ for Hakone, $m_{\th} = 1.0$ for Wakayama, and $m_{\th} = 0.5$ for CF. See Fig.~S7--9 in the Supplemental Material \cite{SM} for the larger threshold magnitude.

Because the SC catalog contains mainshock–aftershock sequences, STAI must be corrected. We follow Refs. \cite{Davidsen2011, Xiong2023} and introduce the time-dependent completeness magnitude $m_{\c t}(t, m)$:
\begin{equation}
m_{\c t}(t, m) 
\coloneqq m - 4.5 - 0.75\log_{10}t
\end{equation}
at elapsed time $t$ (days) after a mainshock with $m \ge 6$ \cite{Helmstetter2006}.
Time intervals during which $m_{\c t}(t,m) \ge m_{\th}$ are considered potentially affected by STAI, and events occurring during these intervals are excluded.
We further require an inter-event time exceeding $120$ s.


\begin{figure}
\begin{center}
\includegraphics[width=1.0\columnwidth]{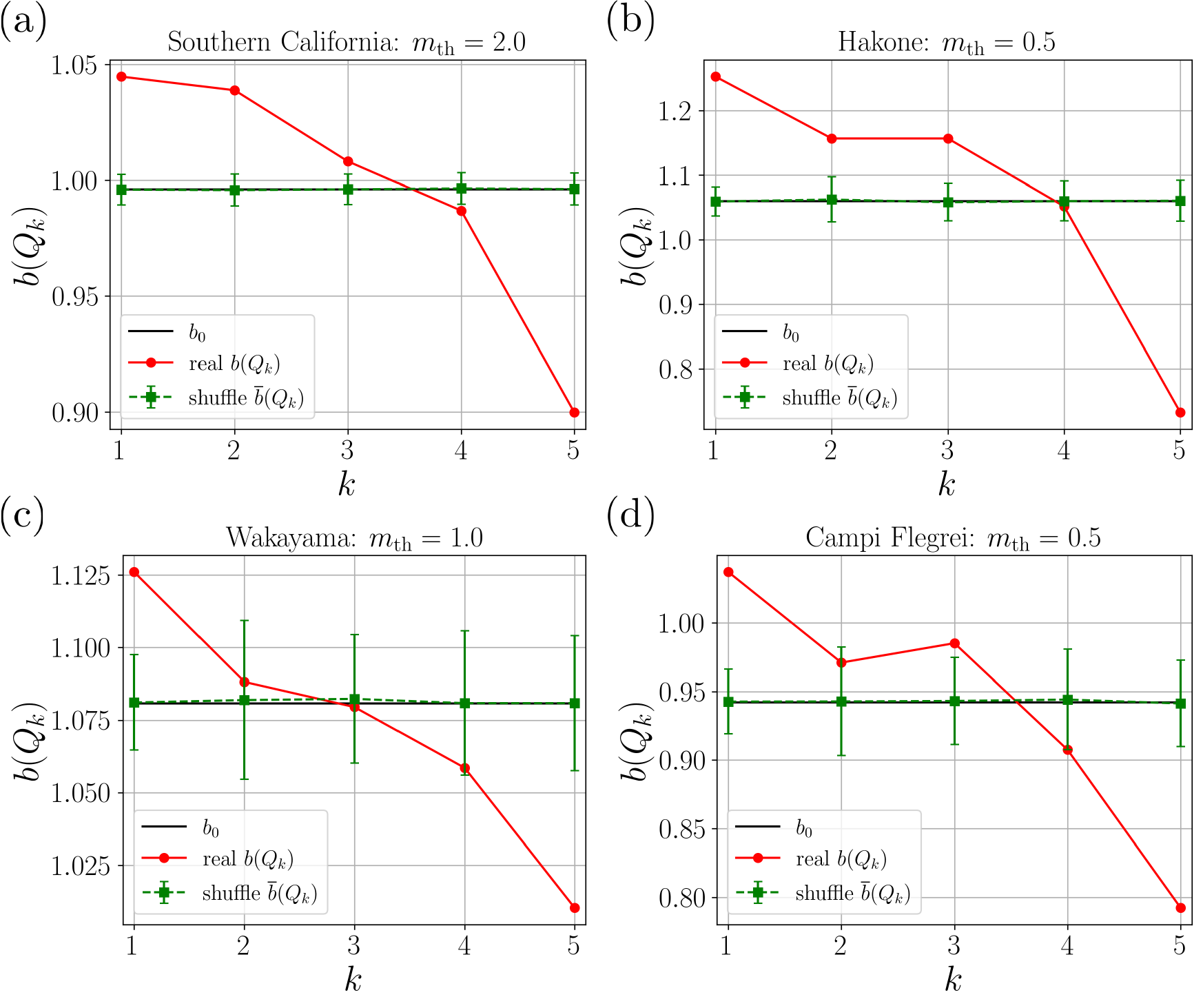}
\caption{The conditional $b$-value $b(Q_k)$ for each condition $Q_k$ in (a) SC, (b) Hakone, (c) Wakayama, and (d) CF. For comparison, conditional $b$-values are computed from $1{,}000$ shuffled catalogs. The mean and standard deviation are denoted by $\overline{b}(Q_k)$ and $\sigma_b(Q_k)$, respectively, and error bars represent $\sigma_b(Q_k)$. Note that $\overline{b}(Q_k)$ and $b_0$ overlap and are statistically indistinguishable.}
\label{fig:b}  
\end{center}
\end{figure}

{\textit{Conditional $b$-value.--}}
To quantify how a preceding event affects the magnitude distribution of the subsequent event, we introduce the conditional $b$-value.
\begin{align}
b(Q_k)
\coloneqq \frac{\log_{10}{e}}{\expval{m \mid Q_k} - m_{\th}}. \label{eq:b}
\end{align}
Here $\langle m \mid Q_k\rangle \equiv \langle m_n \mid m_{n-1}\in Q_k\rangle$ denotes the conditional mean of $m_n$, where ${Q_k}$ ($k=1,\ldots,5$) are the five quantile groups obtained by sorting $m_{n-1}$ in ascending order. Specifically, $Q_1$ ($Q_5$) corresponds to the smallest (largest) preceding magnitudes. Note that the mean magnitude belongs to $Q_4$, and most magnitudes in $Q_5$ lie only slightly above it. Thus, $Q_5$ does not necessarily represent large earthquakes.

In the unconditional case, $\langle m \mid Q_k \rangle$ reduces to the unconditional mean $\langle m \rangle$, and the corresponding $b$-value is denoted by $b_0$. If consecutive magnitudes are uncorrelated, then $b(Q_k)=b_0$.

Figure~\ref{fig:b} shows that the conditional $b$-value $b(Q_k)$ decreases with increasing $k$, implying positive correlations between consecutive magnitudes: larger (smaller) preceding events tend to be followed by larger (smaller) subsequent events.

To assess statistical significance, we repeat the analysis using shuffled magnitude pairs $(m_{n-1}, m_k)$, where $m_k$ is randomly drawn from the original catalog. The conditional $b$-value for shuffled catalogs is well approximated by a Gaussian distribution with mean $\overline{b}(Q_k)$ and standard deviation $\sigma_b(Q_k)$ (see Fig.~S11 in the Supplement Material \cite{SM}). The average over $1{,}000$ shuffled catalogs, denoted by $\overline{b}(Q_k)$, is shown in Fig.~\ref{fig:b} with error bars corresponding to one standard deviation $\sigma_b(Q_k)$. As expected, the shuffled conditional $b$-values are indistinguishable from $b_0$, indicating the absence of magnitude clustering.

In contrast, $b(Q_k)$ shows significant deviations from both $b_0$ and $\overline{b}(Q_k)$ in all four catalogs, indicating the presence of magnitude clustering. This tendency persists even after applying stricter corrections for incompleteness, suggesting that the observed magnitude clustering is unlikely to be an artifact of residual catalog incompleteness (see Supplemental Material VIII \cite{SM}).

\begin{figure}
\begin{center}
\includegraphics[width=1.0\columnwidth]{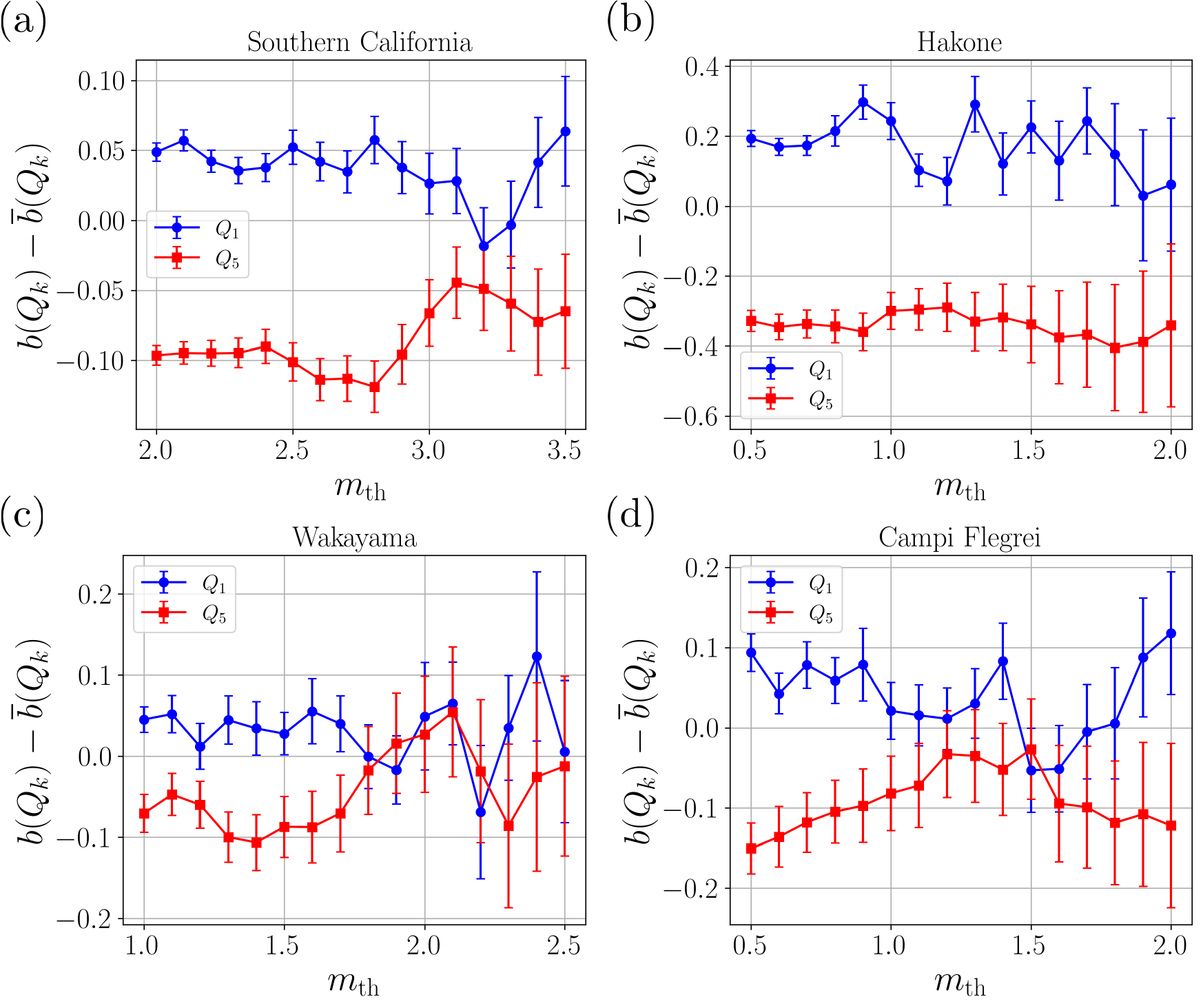}
\caption{Dependence of the conditional $b$-value difference, $b(Q_k) - \overline{b}(Q_k)$, on the threshold magnitude $m_{\rm th}$ for (a) SC, (b) Hakone, (c) Wakayama, and (d) CF. Here, $\overline{b}(Q_k)$ and $\sigma_b(Q_k)$ denote the mean and standard deviation obtained from $1{,}000$ shuffled catalogs, respectively. Error bars represent $\sigma_b(Q_k)$.}
\label{fig:b_th}  
\end{center}
\end{figure}

We further examine how the conditional $b$-value $b(Q_k)$ depends on the threshold magnitude $m_{\rm th}$. Figure~\ref{fig:b_th} shows the difference from the average for shuffled catalogs, $b(Q_k) - \overline{b}(Q_k)$, for $Q_1$ and $Q_5$ for several values of threshold magnitudes above the nominal completeness magnitude. If successive magnitudes are independent, the difference vanishes. 

For all four catalogs, the difference remains appreciably different from zero over a certain range of threshold magnitudes. Therefore, the observed magnitude clustering persists even when the analysis is restricted to events well above the nominal completeness magnitude. This indicates that magnitude clustering here is unlikely to be an artifact of STAI. For even higher threshold magnitudes, however, the catalogs contain too few events to permit a reliable assessment, as reflected in the large error bars.

{\textit{Conditional cumulative distribution.--}}
To examine magnitude clustering in more detail, Fig.~\ref{fig:cumdif} shows the difference $P_{\mathrm c}(m \mid Q_k) - P_{\mathrm{uc}}(m)$ between the conditional and unconditional cumulative distributions. Here $P_{\mathrm c}(m \mid Q_k)$ denotes the probability that $m_n \ge m$ given $m_{n-1}\in Q_k$, while $P_{\mathrm{uc}}(m)$ is the corresponding unconditional distribution following the GR law. If successive magnitudes are independent, this difference vanishes.

For all four catalogs, large preceding events ($m_{n-1} \in Q_5$) increase the probability of large subsequent magnitudes relative to the unconditional distribution $P_{\uc}(m)$, reaching up to about $15 \%$ in the Hakone swarm. Conversely, when the preceding earthquake belongs to $Q_1$, the subsequent event tends to have a smaller magnitude. This deviation from the i.i.d. assumption demonstrates magnitude clustering at the distribution level, consistent with the conditional $b$-value analysis.

Catalog incompleteness stems from the limited detectability of small earthquakes, which are often masked by coda waves from preceding large events. As a result, $P_{\mathrm c}(m \mid Q_5)$ is particularly susceptible to this bias. The effect is weaker for small preceding events ($m_{n-1} \in Q_1$), and therefore an enhanced probability of small consecutive events in this case is unlikely to be an artifact. However, the unconditional distribution and shuffled benchmark catalogs are also affected by the underestimation of small events, leading to an apparent decrease in $b_0$ and $\overline{b}(Q_k)$. Consequently, spurious correlations among small magnitudes may also arise from incompleteness.

\begin{figure}
\begin{center}
\includegraphics[width=1.0\columnwidth]{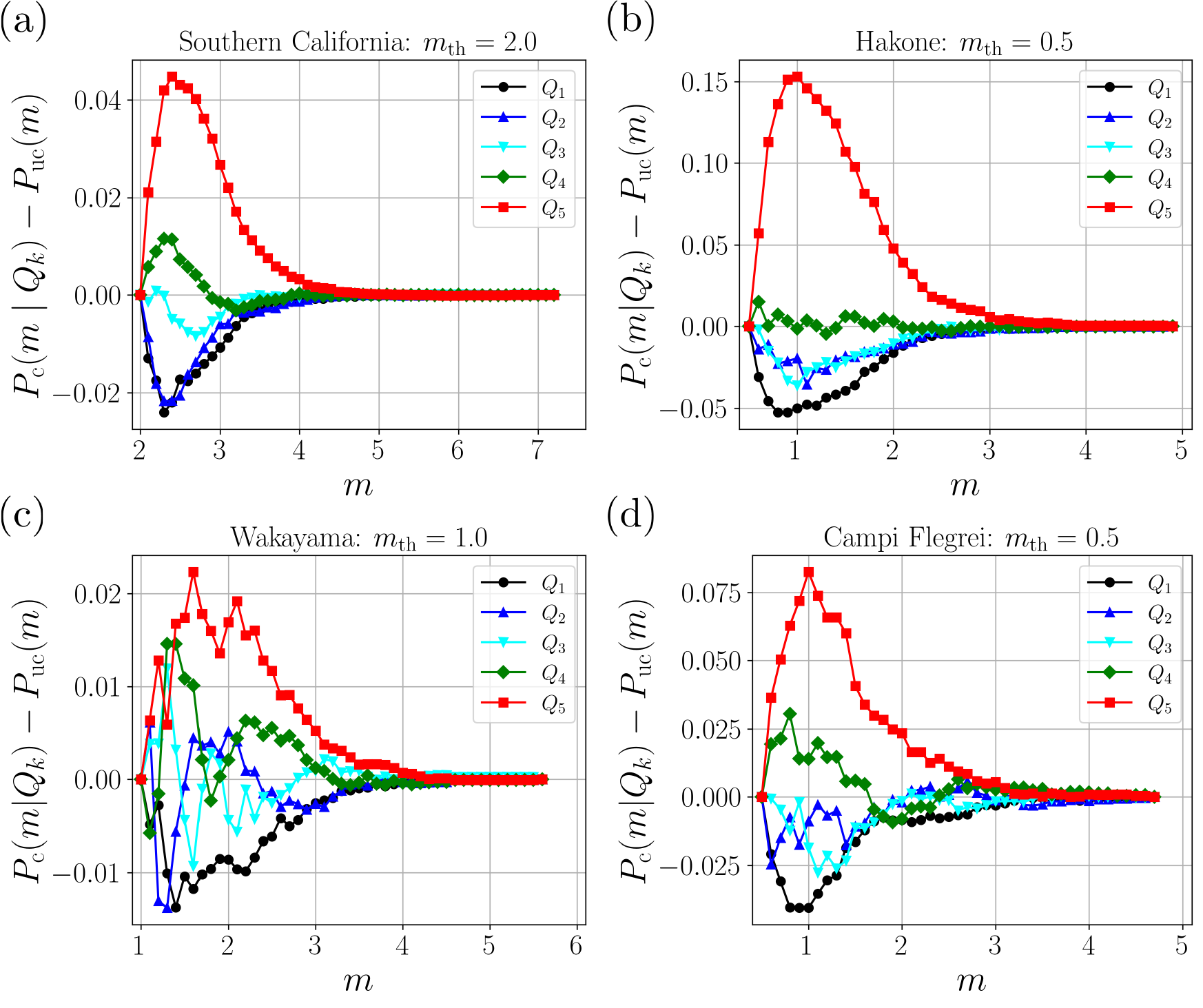}
\caption{The cumulative distribution difference $P_{\c}(m \mid Q_k) - P_{\uc}(m)$ for each condition $Q_k$ in (a) SC, (b) Hakone, (c) Wakayama, and (d) CF. When $P_{\mathrm c}(m \mid Q_k) < P_{\mathrm{uc}}(m)$, the conditional distribution is steeper, corresponding to a larger $b$-value.}
\label{fig:cumdif}   
\end{center}
\end{figure}

{\textit{Information gain.--}}
We quantify the extent of magnitude clustering using the Kullback--Leibler (KL) divergence \cite{Cover} between the conditional and unconditional magnitude distributions, $p_{\mathrm c}(m \mid Q_k)$ and $p_{\mathrm{uc}}(m)$. Specifically,
\begin{align}
&D_{\KL}[p_{\c}(Q_k)||p_{\uc}]
\coloneqq \int dm\,p_{\c}(m \mid Q_k)\log{\qty[\frac{p_{\c}(m \mid Q_k)}{p_{\uc}(m)}]}.   \label{eq:KL}
\end{align}
This quantity measures the information gain relative to the GR law obtained by conditioning on the preceding magnitude falling in $Q_k$.

To provide a more intuitive reference scale, we also compute the KL divergence between the unconditional magnitude distribution $p_{\uc}(m)$ and a hypothetical uniform distribution $p_{\uni}(m)$ corresponding to $b=0$. Specifically, $D_{\KL}[p_{\uc}||p_{\uni}]$.
This quantity measures the information gain obtained from knowing the correct $b$-value relative to $b = 0$.
We then define the relative information gain as
\begin{align}
&\rho(Q_k)
\coloneqq \frac{D_{\KL}[p_{\c}(Q_k)||p_{\uc}]}{D_{\KL}[p_{\uc}||p_{\uni}]}.  \label{eq:rho}
\end{align}
The quantity in Eq.~(\ref{eq:rho}) averaged over the five quantile groups is denoted by $\langle \rho \rangle$.
\begin{align}
&\langle \rho \rangle
\coloneqq \frac{1}{5}\sum_{k=1}^5 \rho(Q_k)
\label{eq:rho_av}
\end{align}
The quantities in Eqs.~(\ref{eq:rho}) and (\ref{eq:rho_av}) measure the information gain from magnitude clustering relative to that of the GR law, both referenced to the uniform distribution ($b = 0$). Because the GR law encodes substantially more information, $\rho(Q_k) < 1$ is expected. Yet even $\rho(Q_k) \simeq 0.05$ is meaningful, since it indicates that magnitude clustering accounts for $5\%$ of the information contained in the GR law itself.

Figure~\ref{fig:rho} shows $\rho(Q_k)$ and $\expval{\rho}$ computed for the catalogs. Similar to the conditional $b$-value, a shuffled average $\overline{\rho}(Q_k)$ and standard deviation $\sigma_{\rho}(Q_k)$ are calculated using $1{,}000$ shuffled catalogs. The standard deviations are shown as error bars. Ideally, $\overline{\rho}(Q_k)$ should vanish for shuffled catalogs, whereas it has a small nonzero value due to finite sample size.

The relative information gain $\rho(Q_k)$ differs significantly from the shuffled benchmark $\overline{\rho}(Q_k)$, most prominently for $Q_5$. This indicates that large preceding events carry greater predictive information than small ones. Yet $\rho(Q_k)$ remains of order $10^{-3}$–$10^{-2}$, indicating that magnitude clustering contributes only subtle information relative to the GR law.

For the Wakayama swarm, $\rho(Q_k)$ remains within $2\sigma_{\rho}(Q_k)$ of the shuffled benchmark, indicating only marginal evidence for magnitude clustering. A more definitive conclusion would require larger data sets to robustly estimate the full conditional distribution $p_{\c}(m \mid Q_k)$, beyond what is needed for $P_{\c}(m \mid Q_k)$ or $b(Q_k)$. 

We note that the KL divergence is not the only measure to quantify magnitude clustering. For example, the $L^1$ norm provides an alternative measure of the difference between distributions. It exhibits a trend consistent with that of the KL divergence (see Fig.~S6 in the Supplemental Material \cite{SM}).

\begin{figure}
\begin{center} 
\includegraphics[width=1.0\columnwidth]{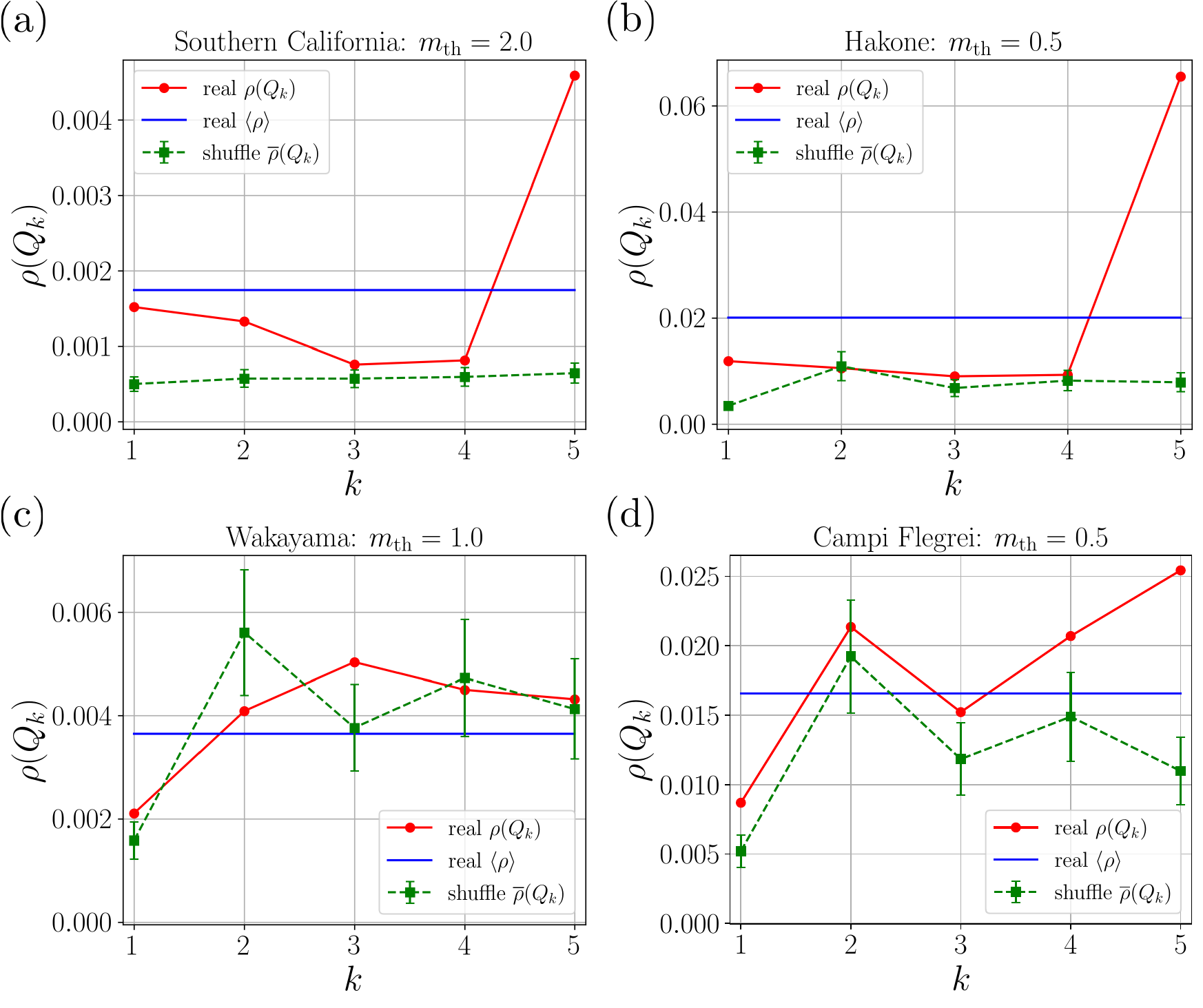}
\caption{The relative information gain $\rho(Q_k)$ in (a) SC, (b) Hakone, (c) Wakayama, and (d) CF. To assess statistical significance, the shuffle average $\overline{\rho}(Q_k)$ and the standard deviation $\sigma_{\rho}(Q_k)$ as error bar for $1{,}000$ shuffled catalogs is also shown.}
\label{fig:rho}   
\end{center}
\end{figure}

{\textit{Synthetic seismicity by physical model.--}}
To independently test magnitude clustering, we analyze synthetic seismicity generated by the Olami–Feder–Christensen (OFC) model \cite{Olami1992}, which reproduces both the GR and Omori laws \cite{Hergarten2002}. Because all events are fully detectable in simulations, the synthetic catalog is free from STAI. This enables validation of magnitude clustering without incompleteness effects.

While magnitude clustering in the OFC model has been examined through the distribution of magnitude differences $m_{n}-m_{n-1}$ \cite{Shcherbakov2013, Lippiello2013}, we instead quantify it using the conditional $b$-value, cumulative distribution, and the relative information gain. This formulation allows a direct and quantitative comparison between natural and synthetic seismicity.

The OFC model is defined on an $L \times L$ square lattice with site energies $E_i$. Energies are initially drawn uniformly in $[0,E_{\mathrm{th}}]$. The system is uniformly loaded until $\max_i E_i = E_{\mathrm{th}}$ (we set $E_{\mathrm{th}}=1$), after which sites with $E_i \ge E_{\mathrm{th}}$ topple, reset to zero, and transfer a fraction $\alpha E_i$ equally to their nearest neighbors. The resulting avalanche proceeds until all sites are subcritical, defining an earthquake event. Here $0<\alpha \le 0.25$ is the transmission parameter. We adopt open boundary conditions, where $\alpha E_i$ is discarded at the boundaries upon toppling.

The event size $S$ is the total number of topplings, with magnitude defined as $m=\log_{10} S$. After discarding the first $10^9$ events to reach steady state, we analyze the subsequent $10^8$ events. Results shown correspond to $L=256$, $\alpha=0.20$, and $m_{\mathrm{th}}=1.0$, as the qualitative behavior is unchanged for other parameters.

Figure~\ref{fig:OFC} presents (a) the conditional $b$-value $b(Q_k)$, (b) the cumulative distribution difference $P_{\mathrm c}(m \mid Q_k) - P_{\mathrm{uc}}(m)$, and (c) the relative information gain $\rho(Q_k)$. Both the conditional distributions and $b(Q_k)$ indicate positive correlations between successive magnitudes. The information gain $\rho(Q_k)$ significantly exceeds the shuffled benchmark and peaks at $Q_5$. This trend mirrors that of natural seismicity. Since STAI is absent in the simulations, magnitude clustering in the OFC model is intrinsic. However, the amplitudes of all measures are comparable to the Wakayama case and substantially smaller than those for SC, Hakone, and CF.

\begin{figure*}
\begin{center}
\includegraphics[width=1.9\columnwidth]{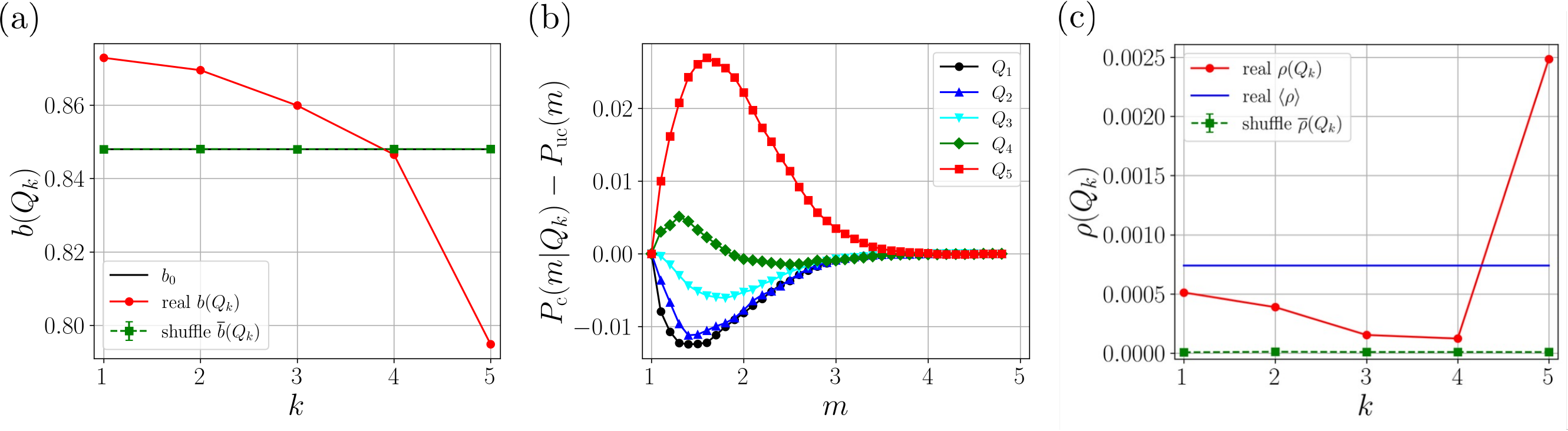}
\caption{(a) The conditional $b$-value $b(Q_k)$ and (c) the relative information gain $\rho(Q_k)$ for each condition $Q_k$ in the OFC model. To assess statistical significance, the shuffle average $\overline{b}(Q_k)$, $\overline{\rho}(Q_k)$ and the standard deviation $\sigma_{\rho}(Q_k)$, $\sigma_{\rho}(Q_k)$ as error bar for $1{,}000$ shuffled catalogs is also shown, respectively. (b) The cumulative distribution difference $P_{\c}(m \mid Q_k) - P_{\uc}(m)$ for each condition $Q_k$ in the OFC model.}
\label{fig:OFC}   
\end{center}
\end{figure*}

{\textit{Discussions and conclusions.--}}
We investigate magnitude clustering in natural and synthetic seismicity and quantify its information gain using the KL divergence. Both the conditional $b$-value and the conditional cumulative distribution consistently reveal magnitude clustering in ordinary earthquakes (Southern California), swarms (Hakone, Wakayama, and Campi Flegrei), and synthetic seismicity (the OFC model). This indicates that magnitude clustering is a robust feature across different tectonic settings and types of seismicity. However, despite our careful correction for STAI, we cannot completely rule out its residual effects. This is particularly because the magnitude thresholds adopted in this study may not be sufficiently conservative.

Magnitude clustering reflects positive correlations between consecutive magnitudes. Particularly, large preceding events carry greater predictive information about subsequent events. This property may have implications for earthquake risk assessment.

For Hakone swarms, the conditional GR law assigns, on average, approximately $2 \%$ higher likelihood to the observed magnitudes than the unconditional GR law. Although modest, this systematic improvement indicates that magnitude clustering provides non-negligible predictive information beyond the GR law. The information gain measured by the KL divergence relative to the GR law is up to approximately $0.1$ bit (about $7\%$) per event. Information gain of $0.1$ bit means that the unconditional GR law loses, on average, $0.1$ bit of log-likelihood per event relative to the conditioned distribution. 

Although the information gain is modest, it yields appreciable changes in the tail of the magnitude distribution. The conditioned GR law exhibits the $b$-value up to $0.3$ smaller than that of the unconditional GR law. Such reduction substantially enhances the probability of large events. For example, assuming $m_{\rm th}=2.0$, the probability of observing an event with $m \ge 6$ becomes approximately $10^{0.3(6-2)} \simeq 16$ times larger than that predicted by the unconditional GR law. The relative information gain is smaller in different regions, but remains non-negligible and still provides measurable predictive information beyond the unconditional GR law. 

Our analysis employs only five quantile groups, such that $Q_5$ largely contains magnitudes only slightly above the mean, limiting our ability to isolate truly large events. Moreover, we consider only consecutive magnitudes ($m_{n-1} \to m_n$). A finer quantile resolution and inclusion of longer magnitude histories could refine the characterization of magnitude clustering, but this would require substantially larger data sets.

To mitigate data limitations, physical models of earthquakes may offer deeper insight into the mechanisms underlying magnitude clustering. Such investigations could ultimately provide a unified perspective on broader issues in statistical seismology, including the relationship between stress and the $b$–value \cite{Schorlemmer2005} and real-time $b$-value monitoring for earthquake forecasting \cite{Gulia2019}.

Previous studies suggest that the degree of nonstationarity in seismicity may be central to magnitude clustering \cite{Khajehdehi2024}. Consistently, our results indicate that nonstationary seismicity (Southern California, Hakone, and Campi Flegrei) exhibits stronger magnitude clustering than more stationary cases (Wakayama and the OFC model), as quantified by the relative information gain. Nevertheless, these examples are insufficient to draw firm conclusions. In addition, catalog incompleteness may be more pronounced under nonstationary conditions. Further quantitative investigation is needed to elucidate the physical origin of magnitude clustering.

Another direction for future research is to incorporate magnitude correlations into the ETAS framework, for example through a conditional magnitude distribution with a modified $b$-value \cite{Nandan2019, Nandan2022}. Such an extension would allow the improvement in forecasting skill to be quantified in terms of likelihood gain or information gain.

{\textit{Acknowledgments.--}}
This study was supported by JST SPRING (No. JPMJSP2138) and JSPS KAKENHI (Nos. JP21H05201 and 25K00927). Additionally, MEXT programs, Data Creation and Utilization Type Material Research and Development Project (No. JPMXP1122684766) and The Second Earthquake and Volcano Hazards Observation and Research Program (Earthquake and Volcano Hazard Reduction Research), are gratefully acknowledged.



\renewcommand{\thefigure}{S\arabic{figure}}
\renewcommand{\thetable}{S\arabic{table}}
\renewcommand{\bibnumfmt}[1]{[S#1]}
\renewcommand{\citenumfont}[1]{S#1}

\pagebreak

\onecolumngrid
\hspace{2cm}
\begin{center}
\textbf{\large Supplemental Material for \\
``Earthquake magnitude clustering revealed by information gain''}\\[.2cm]
\textbf{\large by Shuta Mikami and Takahiro Hatano}\\[.2cm]
\end{center}


\maketitle

\section{Earthquake Catalogs}

\subsection{Details of Earthquake Catalogs}
In this Letter, we analyze three earthquake catalogs in Southern California (SC), Hakone, Wakayama, and Campi Flegrei (CF). Hakone catalog is provided by the Hot Spring Research Institute \cite{Yukutake2015_SM}. Otherwise, we use the relocated catalog \cite{Hauksson2012_SM, SCEDC_SM} for SC, the Japan meteorological agency unified earthquake catalog \cite{JMA_SM} for Wakayama, and the INGV-OV seismological database \cite{CF_SM} for CF. Table \ref{tab:catalog} summarizes the details of the earthquake catalogs.

\begin{table*}[h]
\begin{center}
\caption{The details of the earthquake catalogs.}

\setlength{\tabcolsep}{10pt}
\begin{tabular}{cccccc} \hline \hline
Region            & Period & Latitude & Longitude & Depth \\ \hline\hline
Southern California & 01/01/1981 -- 31/12/2018 & $[30.00^{\circ}, 37.50^{\circ}]$ & $[-122.00^{\circ}, -113.10^{\circ}]$ & $\leq$ 49.1 km \\ 
Hakone           & 06/04/1995 -- 31/10/2015 & $[35.15^{\circ}, 35.35^{\circ}]$ & $[138.90^{\circ}, 139.10^{\circ}]$ & $\leq$ 8.0 km \\ 
Wakayama          & 01/01/2003 -- 31/12/2020 & $[33.85^{\circ}, 34.35^{\circ}]$ & $[135.00^{\circ}, 135.50^{\circ}]$ & $\leq$ 20.0 km 
\\ 
Campi Flegre          & 03/01/2020 -- 31/12/2025 & $[40.77^{\circ}, 40.90^{\circ}]$ & $[14.05^{\circ}, 14.43^{\circ}]$ & $\leq$ 9.9 km \\ \hline \hline
\end{tabular}

\label{tab:catalog}
\end{center}
\end{table*}

\subsection{Completeness Magnitude}
\begin{figure}[H]
\begin{center}
\includegraphics[width=\columnwidth]{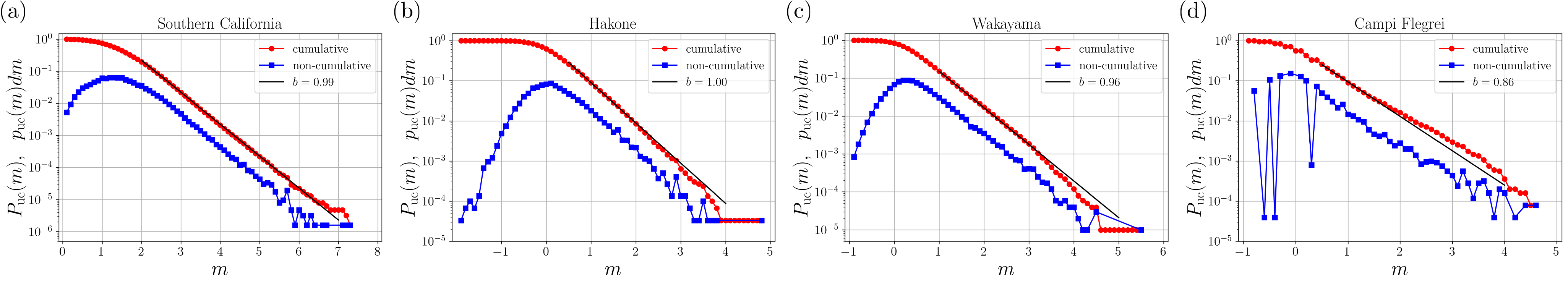}
\caption{The magnitude distributions for (a) SC, (b) Hakone, (c) Wakayama, and (d) CF.}
\label{fig:MD}
\end{center}
\end{figure}

To verify the completeness of the catalogs, the magnitude distributions for SC, Hakone, Wakayama, and CF are shown in Fig.~\ref{fig:MD}. 

A characteristic magnitude is observed below which the Gutenberg--Richter law (GR) law no longer holds, primarily due to the limited detectability of smaller events. The completeness magnitude $m_{\c}$ is defined as the minimum magnitude above which the GR law is satisfied. Here, $m_{\c}$ is estimated using the maximum curvature method—i.e., by identifying the peak of the unconditional magnitude distribution $p_{\uc}(m)$ \cite{Woessner2005_SM}. The resulting values are $m_{\c} = 1.3$ for SC, $m_{\c} = 0.1$ for Hakone, $m_{\c} = 0.2$ for Wakayama, and $m_{\c} = -0.1$ for CF.

The threshold magnitude $m_{\th}$ is defined as a parameter chosen above the completeness magnitude. Events with $m < m_{\th}$ are excluded from the analysis.

\subsection{Seismicity}
\begin{figure}[H]
\begin{center}
\includegraphics[width=\columnwidth]{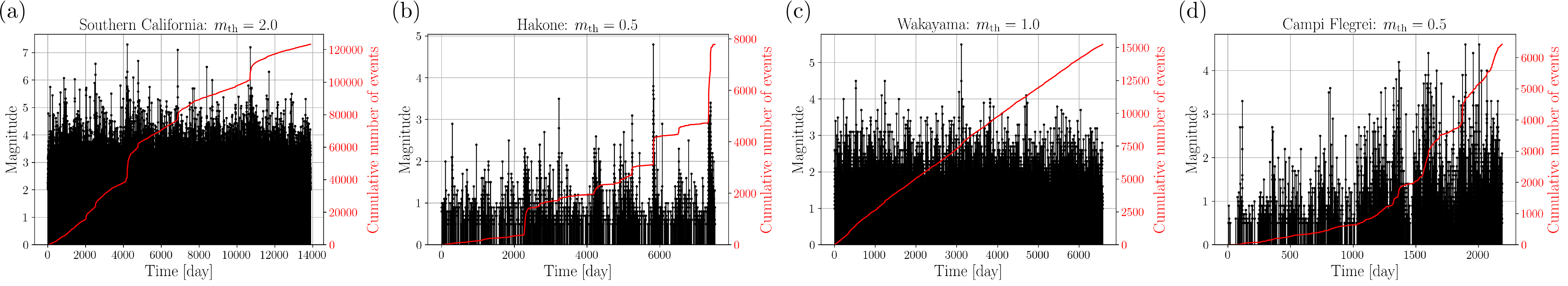}
\caption{The magnitudes and cumulative number of events as functions of time for (a) SC, (b) Hakone, (c) Wakayama, and (d) CF, for $m \ge m_{\th}$.}
\label{fig:NS}
\end{center}
\end{figure}

Figure~\ref{fig:NS} displays the magnitudes and cumulative number of events as functions of time for SC, Hakone, Wakayama, and CF, for $m \ge m_{\th}$. Stationary seismicity is characterized by an approximately linear increase in the cumulative number of events. The Wakayama catalog exhibits such behavior, corresponding to an occurrence rate of $2.4$ events per day.

\section{OFC Model}
\begin{figure}[H]
\begin{center}
\includegraphics[width=0.6\columnwidth]{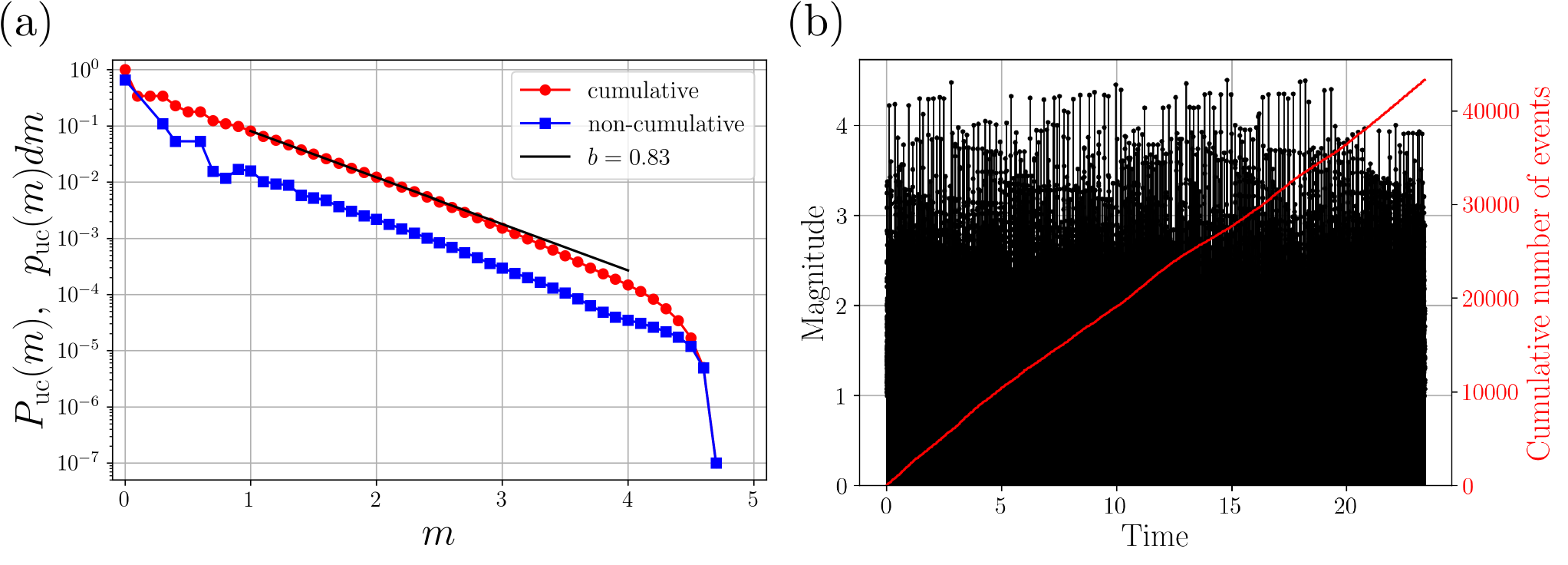}
\caption{(a) The magnitude distribution and (b) the magnitudes and cumulative number of events as functions of time, where only the initial part of the time series is shown, for the OFC model.}
\label{fig:OFC_MD}
\end{center}
\end{figure}

Figure~\ref{fig:OFC_MD} shows the magnitude distribution, as well as the magnitudes and cumulative number of events as functions of time for the OFC model ($L = 256$, $\alpha = 0.20$, $m_\th = 1.0$). The time unit is defined as $E_{\th}/(\text{loading rate})$.

\section{Conditional Distribution}
\begin{figure}[H]
\begin{center}
\includegraphics[width=0.9\columnwidth]{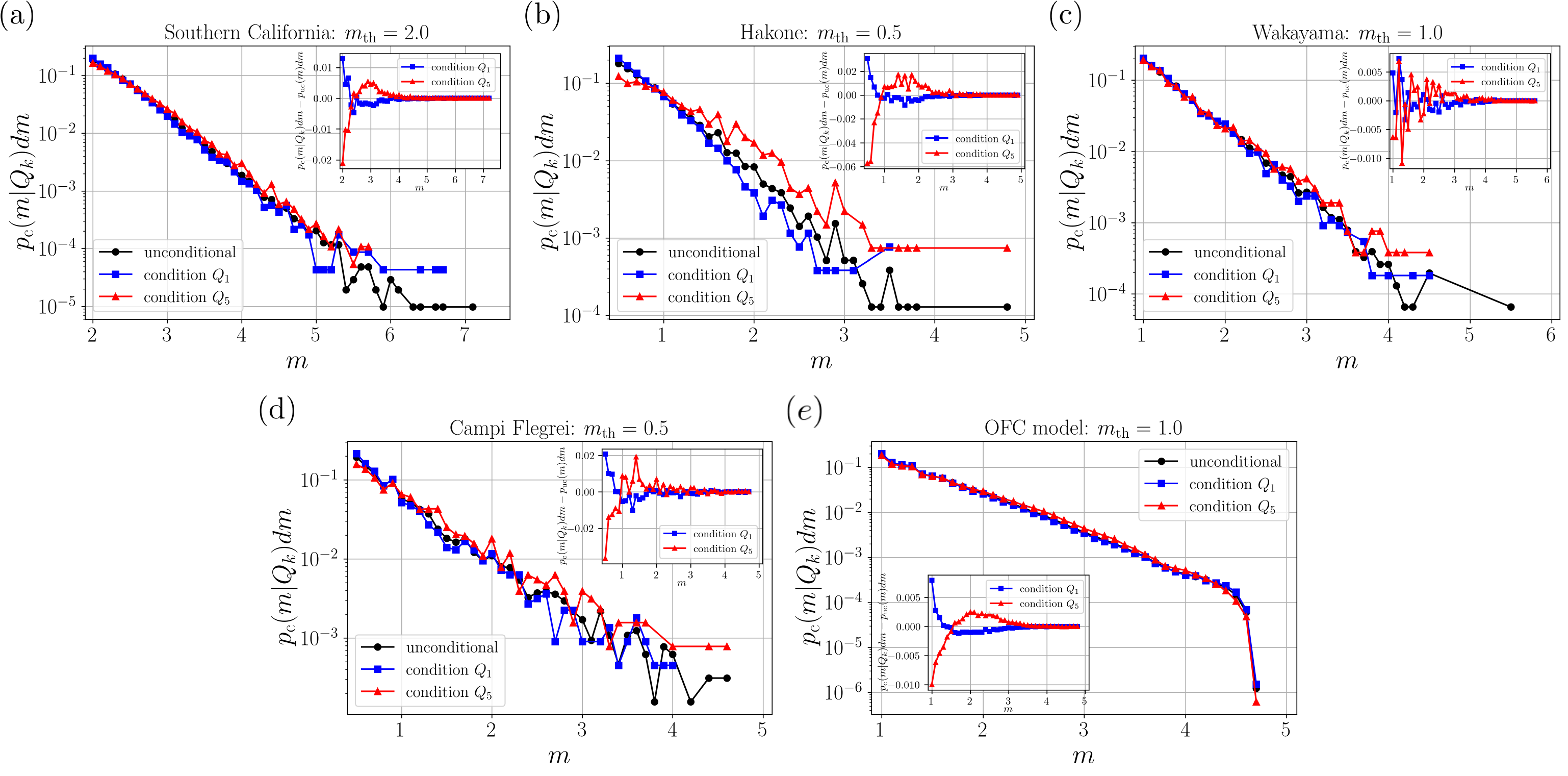}
\caption{The conditional and unconditional magnitude distribution $p_{\c}(m \mid Q_k)$ and $p_{\uc}(m)$ for (a) SC, (b) Hakone, (c) Wakayama, (d) CF, and (e) the OFC model.}
\label{fig:condprob_inset}  
\end{center}
\end{figure}

\begin{figure}[H]
\begin{center}
\includegraphics[width=0.9\columnwidth]{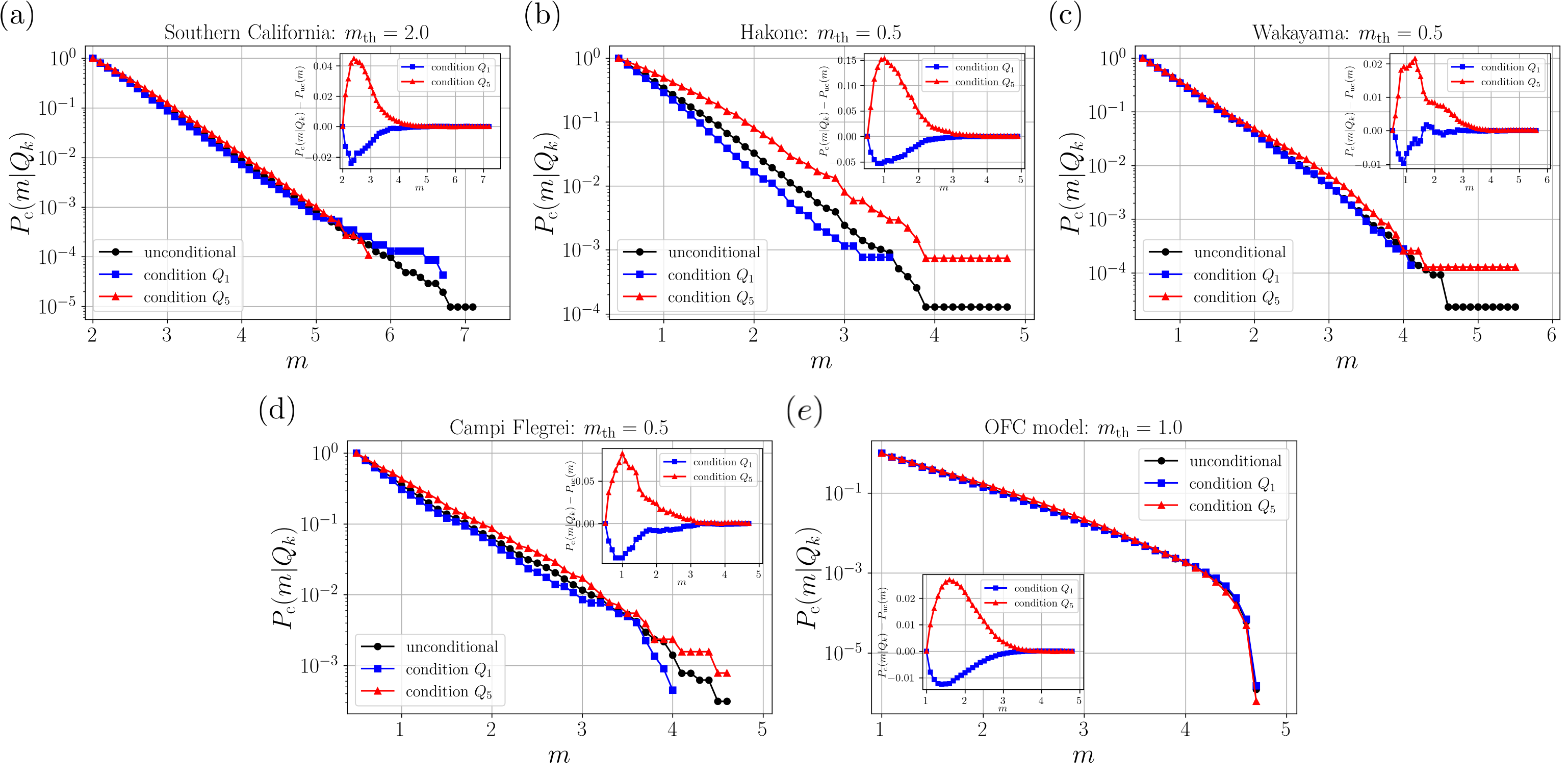}
\caption{The cumulative magnitude distribution $P_{\c}(m \mid Q_k)$ and $P_{\uc}(m)$ for (a) SC, (b) Hakone, (c) Wakayama, (d) CF, and (e) the OFC model.}
\label{fig:cumcondprob_inset}  
\end{center}
\end{figure}

Figures~\ref{fig:condprob_inset} and \ref{fig:cumcondprob_inset} show the conditional and unconditional magnitude distributions $p_{\c}(m \mid Q_k)$ and $p_{\uc}(m)$, and the corresponding cumulative magnitude distributions. We estimate $D_{\KL}[p_{\c}(Q_k)||p_{\uc}]$ from $p_{\c}(m \mid Q_k)$ and $p_{\uc}(m)$.

\section{$L^1$ norm}
Similar to the KL divergence, the $L^1$ norm can work as a measure that quantifies the difference between distributions. The $L^1$ norm and the relative $L^1$ norm are defined by
\begin{align}
&L^1[p_{\c}(Q_k)||p_{\uc}]
\coloneqq \int dm\, \abs{p_{\c}(m \mid Q_k)-p_{\uc}(m)}    \label{eq:L1}  \\
&l(Q_k)
\coloneqq \frac{L^1[p_{\c}(Q_k)||p_{\uc}]}{L^1[p_{\uc}||p_{\uni}]}  \label{eq:l}  \\
&\langle l \rangle
\coloneqq \frac{1}{5}\sum_{k=1}^5 l(Q_k).
\label{eq:l_av}
\end{align}
Unlike the KL divergence, the $L^1$ norm quantifies the distance between distributions as an absolute difference. Although the overall trend of the $L^1$ norm is similar to that of the KL divergence, its magnitude is approximately one order of magnitude larger.

\begin{figure}[H]
\begin{center}
\includegraphics[width=0.9\columnwidth]{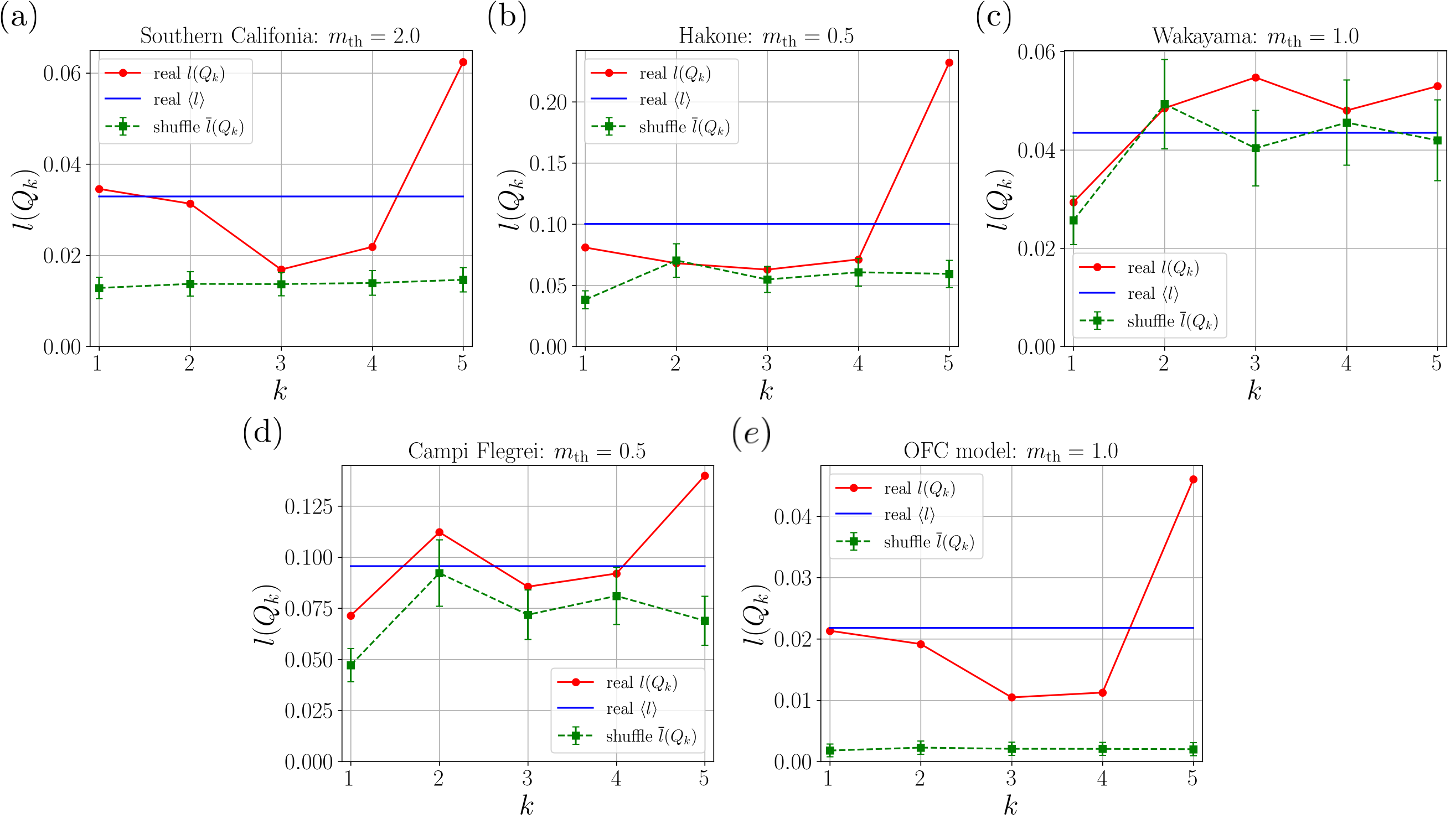}
\caption{The relative $L^1$ norm $l(Q_k)$ for (a) SC, (b) Hakone, (c) Wakayama, (d) CF, and (e) the OFC model. The error bar is the standard deviation for $1{,}000$ shuffled catalogs.}
\label{fig:L1}
\end{center}
\end{figure}

\section{Dependence on the threshold magnitude}
\begin{figure}[H]
\begin{center}
\includegraphics[width=\columnwidth]{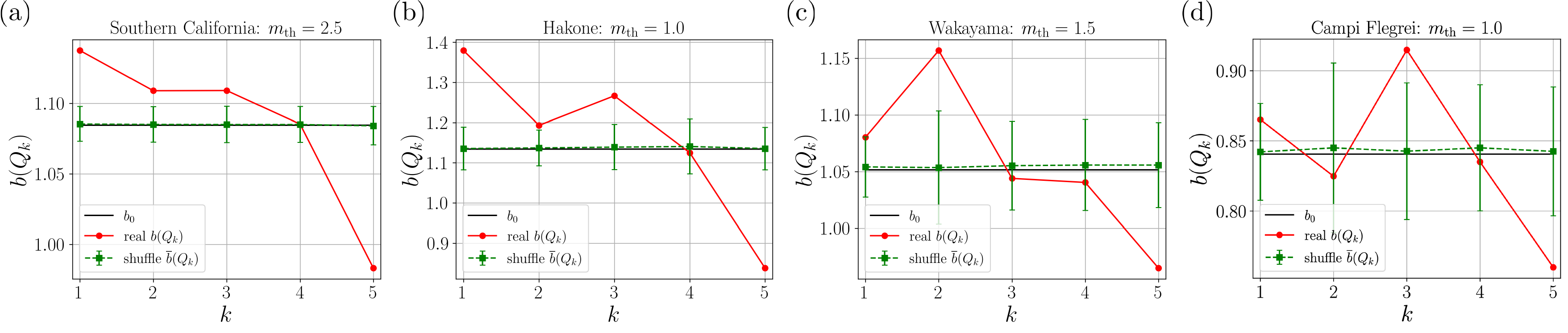}
\caption{The conditional $b$-values $b(Q_k)$ for (a) SC, (b) Hakone, (c) Wakayama, and (d) CF. The shuffled mean $\overline{b}(Q_k)$ and standard deviation $\sigma_b(Q_k)$, obtained from $1{,}000$ shuffled catalogs, are also shown as error bars to assess statistical significance. Note that $\overline{b}(Q_k)$ and $b_0$ overlap and are statistically indistinguishable.}
\label{fig:b_MT}
\end{center}
\end{figure}

\begin{figure}[H]
\begin{center}
\includegraphics[width=\columnwidth]{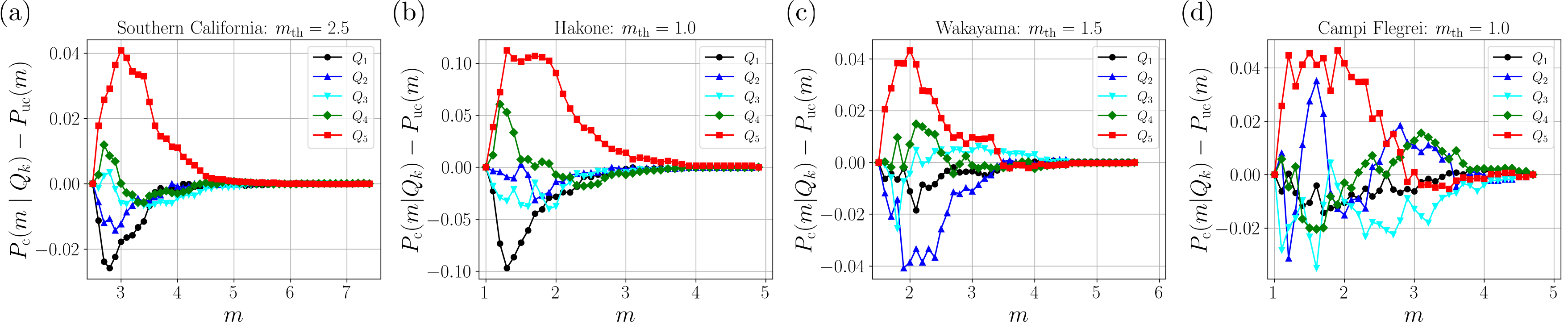}
\caption{The cumulative distribution difference $P_{\c}(m \mid Q_k) - P_{\uc}(m)$ for each condition $Q_k$ in (a) SC, (b) Hakone, (c) Wakayama, and (d) CF.}
\label{fig:cumdif_MT}
\end{center}
\end{figure}

\begin{figure}[H]
\begin{center}
\includegraphics[width=\columnwidth]{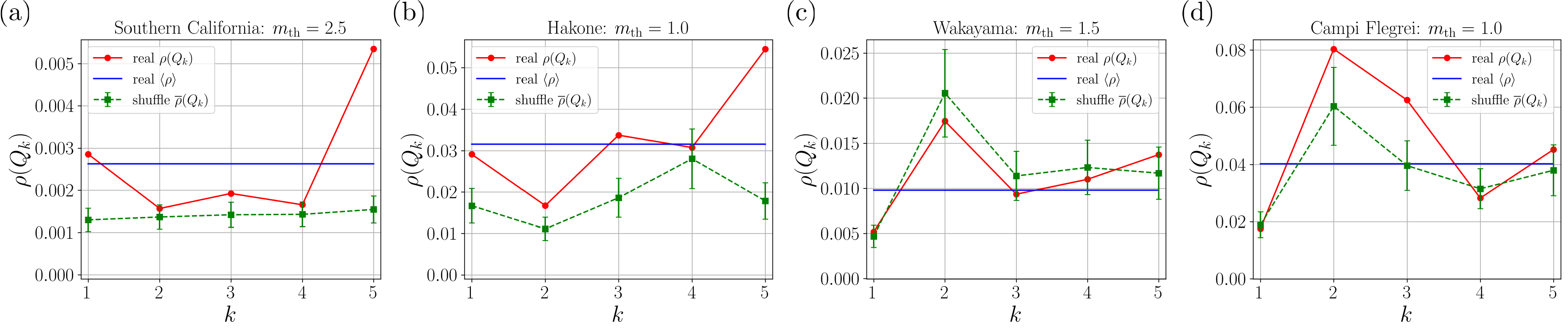}
\caption{The relative information gain $\rho(Q_k)$ for (a) SC, (b) Hakone, (c) Wakayama, and (d) CF. The shuffled mean $\overline{\rho}(Q_k)$ and standard deviation $\sigma_{\rho}(Q_k)$, estimated from $1{,}000$ shuffled catalogs, are also shown as error bars to assess statistical reliability.}
\label{fig:rho_MT}
\end{center}
\end{figure}

To examine the dependence on the threshold magnitude $m_{\th}$, Figs.~\ref{fig:b_MT}, \ref{fig:cumdif_MT},and \ref{fig:rho_MT} shows the conditional $b$-value $b(Q_k)$, the cumulative distribution difference $P_{\c}(m \mid Q_k) - P_{\uc}(m)$, and the information gain $\rho(Q_k)$ for larger threshold.

\section{Relationship between KL divergence and $b$-value}
To gain analytical insight into the overall behavior of the information gain, we derive an approximate expression for the KL divergence $D_{\KL}[p_{\c}(m')||p_{\uc}]$. Taking Fig.~\ref{fig:condprob_inset} into account, we assume
\begin{align}
p_{\uc}(m)
\propto 10^{-b_0(m - m_{\mathrm{th}})}
,\quad
p_{\c}(m \mid m')
\propto 10^{-b(m')(m - m_{\mathrm{th}})}
\end{align}
where the $b$-value depends on the magnitude $m'$ of the preceding event, for $m,m' \in [m_{\th},\infty)$. Note that $p_{\uc}(m)$ and $p_{\c}(m \mid m')$ can both be exponential only if successive magnitudes are uncorrelated, i.e., $b(m') = b_0$. Under this assumption, we obtain
\begin{align}
D_{\KL}[p_{\c}(m')||p_{\uc}]
&= \int dm\,p_{\c}(m \mid m')\log{\qty[\frac{p_{\c}(m \mid m')}{p_{\uc}(m)}]}  \cr
&= \log{\qty[\frac{b(m')}{b_0}]} + \qty[b_0-b(m')](\braket{m}{m'} - m_{\mathrm{th}})\log{10} \cr
&= \frac{b_0}{b(m')}-1+\log{\qty[\frac{b(m')}{b_0}]}  \label{eq:KL_b}
\end{align}
For the catalog results, the shuffled average $\overline{D}_{\KL}[p_{\c}(Q_k)||p_{\uc}]$, computed from $1{,}000$ shuffled realizations, reflects finite-sample effects. To reduce this bias, we define the KL divergence difference
\begin{align}
\delta D_{\KL}[p_{\c}(Q_k)||p_{\uc}]  
\coloneqq D_{\KL}[p_{\c}(Q_k)||p_{\uc}]-\overline{D}_{\KL}[p_{\c}(Q_k)||p_{\uc}].    \label{eq:KL_dif}
\end{align}

\begin{figure}[H]
\begin{center}
\includegraphics[width=0.45\columnwidth]{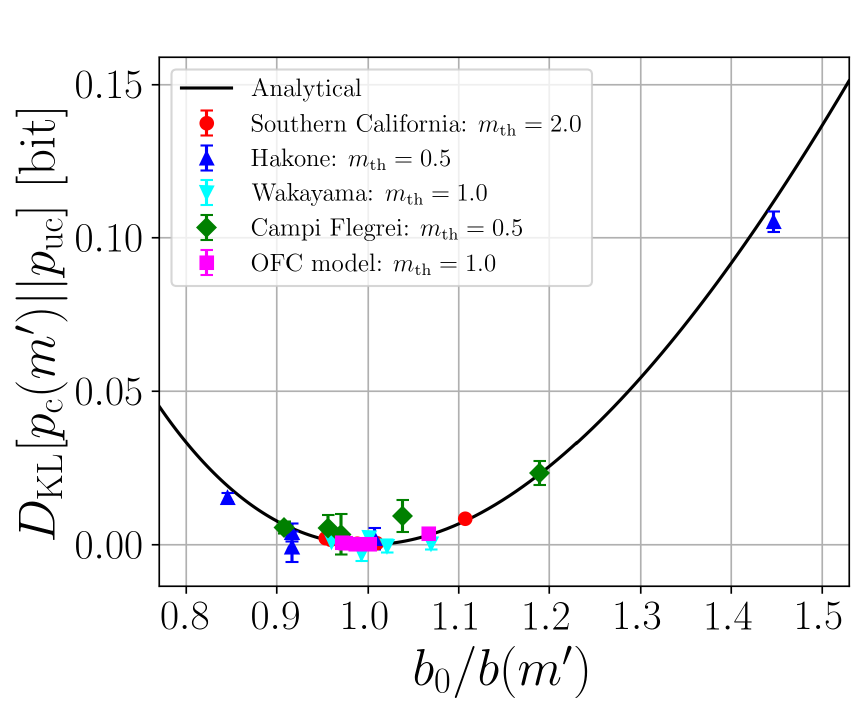}
\caption{Comparison of analytical result of KL divergence \eqref{eq:KL_b} and difference \eqref{eq:KL_dif} for SC, Hakone, Wakayama, CF, the OFC model. The error bar is the standard deviation for $1{,}000$ shuffled catalogs.}
\label{fig:KL_b}   
\end{center}
\end{figure}

Figure~\ref{fig:KL_b} shows the analytical KL divergence given by Eq.~\eqref{eq:KL_b} together with the difference defined in Eq.~\eqref{eq:KL_dif}, directly estimated from $p_{\uc}(m)$ and $p_{\c}(m \mid Q_k)$. Error bars represent one standard deviation obtained from $1{,}000$ shuffled catalogs. The horizontal axis corresponds to the ratio $b_0/b(Q_k)$ for each condition $Q_k$. The overall behavior is in good agreement with Eq.~\eqref{eq:KL_b}, indicating that the information gain is largely determined by the change in the $b$-value. This approach may be more practical because it avoids the need to estimate the full conditional distribution $p_{\c}(m \mid Q_k)$, which would require substantially larger data sets.

Since $D_{\KL}[p_{\uc}||p_{\uni}]$ is of order unity, $\rho(Q_k) \gtrsim 1$ would require $D_{\mathrm{KL}}[p_{\c}(m')||p_{\uc}]$ to exceed $\mathcal{O}(1)$. From Eq.~\eqref{eq:KL_b}, this condition corresponds to $b_0/b(m') \lesssim 0.3$ or $b_0/b(m') \gtrsim 2.4$. Here $b_0$ and $b(m')$ may be interpreted as the incorrectly estimated and true $b$-values, respectively.

In the catalogs analyzed here, $D_{\KL}[p_{\c}(Q_k)||p_{\uc}]$ lies within the range $0.8 \le b_0/b(Q_k) \le 1.5$, indicating that magnitude clustering provides an information gain comparable to correcting a $b$-value at the first or second decimal place.

Furthermore, we also consider $D_{\KL}[p_{\uc}||p_{\uni}]$.
\begin{align}
D_{\KL}[p_{\uc}||p_{\uni}]    
&= \int dm\,p_{\uc}(m)\log{\qty[\frac{p_{\uc}(m)}{p_{\uni}(m)}]}  \cr
&= \expval{\log{p_{\uc}(m)}}_{p_{\uc}(m)} - \expval{\log{p_{\uni}(m)}}_{p_{\uc}(m)}   \cr
&= -\log{p_{\uni}(m)} - H[p_{\uc}] \cr
&=H[p_{\uni}] - H[p_{\uc}] 
\end{align}
Here,
\begin{align}
H[p_{\uni}]
&= -\log{p_{\uni}(m)}
= \log{\qty[m_{\max}-m_{\th}]}   \\
H[p_{\uc}]
&= -\expval{\log{p_{\uc}(m)}}_{p_{\uc}(m)}
= -\expval{\log{\beta_0e^{-\beta_0m}}}_{p_{\uc}(m)}
= -\log{\beta_0}+\beta_0\expval{m}
= 1-\log\beta_0
\qquad (\beta_0 = b_0\log{10})
\end{align}
Therefore, we obtain
\begin{align}
D_{\KL}[p_{\uc}||p_{\uni}]    
&= H[p_{\uni}] - H[p_{\uc}] 
= \log{\qty[m_{\max}-m_{\th}]}-1+\log\beta_0.
\end{align}
Since $m_{\max} - m_{\th}$ and $\beta_0$ are of order 1, $D_{\KL}[p_{\uc}||p_{\uni}]$ is also of order 1. Therefore, $D_{\KL}[p_{\c}(m')||p_{\uc}]$ must be of order $1$ to obtain $\rho(m')$ of order 1.

\section{Dependence on the number of shuffles}
\begin{figure}[H]
\begin{center}
\includegraphics[width=0.45\columnwidth]{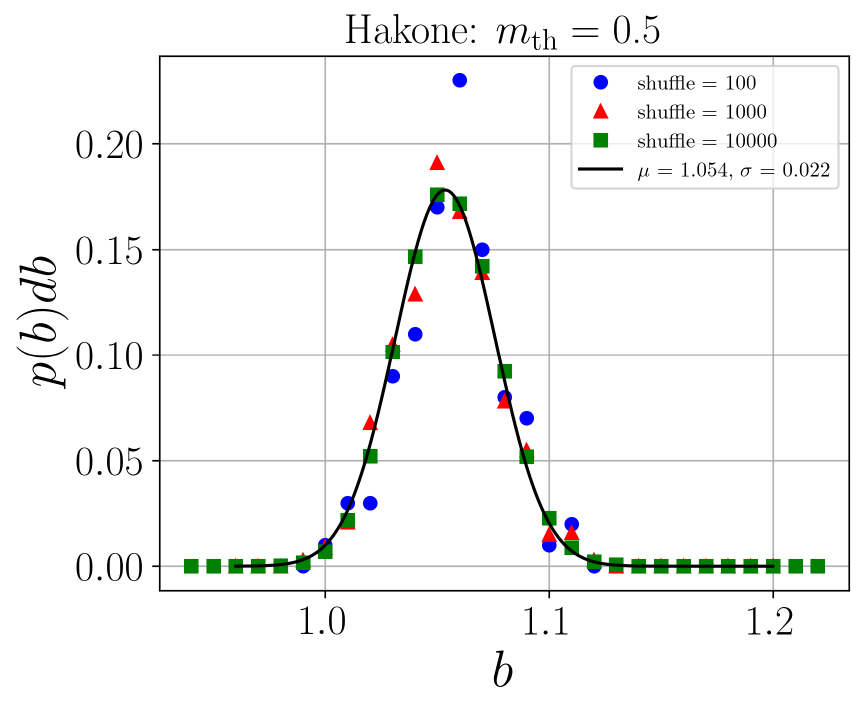}
\caption{The distribution of $b(Q_1)$ for shuffled catalogs of Hakone. The fitting of Gaussian distribution is performed by $1{,}000$ shuffles.}
\label{fig:GD}
\end{center}
\end{figure}

To examine the dependence on the number of shuffles, Fig.~\ref{fig:GD} shows the distribution of $b(Q_1)$ for shuffled catalogs of Hakone. Because there is little difference between $100$ and $10{,}000$ realizations, $1{,}000$ shuffles are sufficient. Similar results are obtained for the other catalogs.

\section{Stricter corrections for incompleteness \label{Appendix:stricter correction}}

Short-term aftershocks incompleteness (STAI), which is a major factor causing spurious magnitude clustering, must be removed carefully. In the main text, we employ a certain criterion to exclude periods that are affected by STAI.
Here we wish to strengthen the evidence for magnitude clustering by adopting an even stricter criterion for STAI.

If STAI exists, smaller events are missed after mainshock, and the detection ability is improved with time elapsed from mainshock. To detect this behavior more effectively, we monitor the minimum magnitude in a small time bin as a function of time elapsed from mainshock. More precisely, the duration between the first and last aftershocks within the first $24$-hours after a mainshock is divided into $10$ log bins, and the minimum magnitude in each bin is plotted as a function of time.

If a catalog is affected by STAI, the minimum magnitude in each bin decreases with time elapsed from mainshock, and eventually saturates to the average completeness magnitude.
Time-dependence of minimum magnitude is empirically described by the following equation.
\begin{align}
m_{\rm cut} 
= m_{\rm main} - A - B\log_{10} t,   \label{eq:time_dependent_mc}  
\end{align}
where $m_{\rm main}$ is the mainshock magnitude, and the coefficients $A$ and $B$ are positive constants.
Hereafter we refer to $m_{\rm cut}$ as the {\it time-dependent cutoff magnitude}. We judge that periods satisfying $m_{\rm cut} \ge m_{\th}$ are affected by STAI. If this duration is shorter than $24$ hours, we extend the period to $24$ hours for prudential purposes \cite{Taroni2024_SM}. These periods, which may be affected by STAI, are excluded from the analyses. Similar to the SC catalog, we additionally require an inter-event time exceeding $120$ s on the Hakone, Wakayama, and CF catalogs.

If the minimum magnitudes do not exhibit time-dependent behavior, namely $B = 0$ and $A = m_{\rm main} - m_{\c}$ in Eq.~(\ref{eq:time_dependent_mc}), we judge that this period is not affected by STAI.

Hereafter we reexamine the four catalogs using the criterion above. Although time-dependent cutoff magnitude described by Eq.~(\ref{eq:time_dependent_mc}) has been known as a useful measure in quantifying STAI in SC, the validity is not known for more general catalogs. Here we check if time-dependent cutoff magnitude also exists in the other catalogs: Hakone, Wakayama, and CF.

\begin{figure}[H]
\begin{center}
\includegraphics[width=0.7\columnwidth]{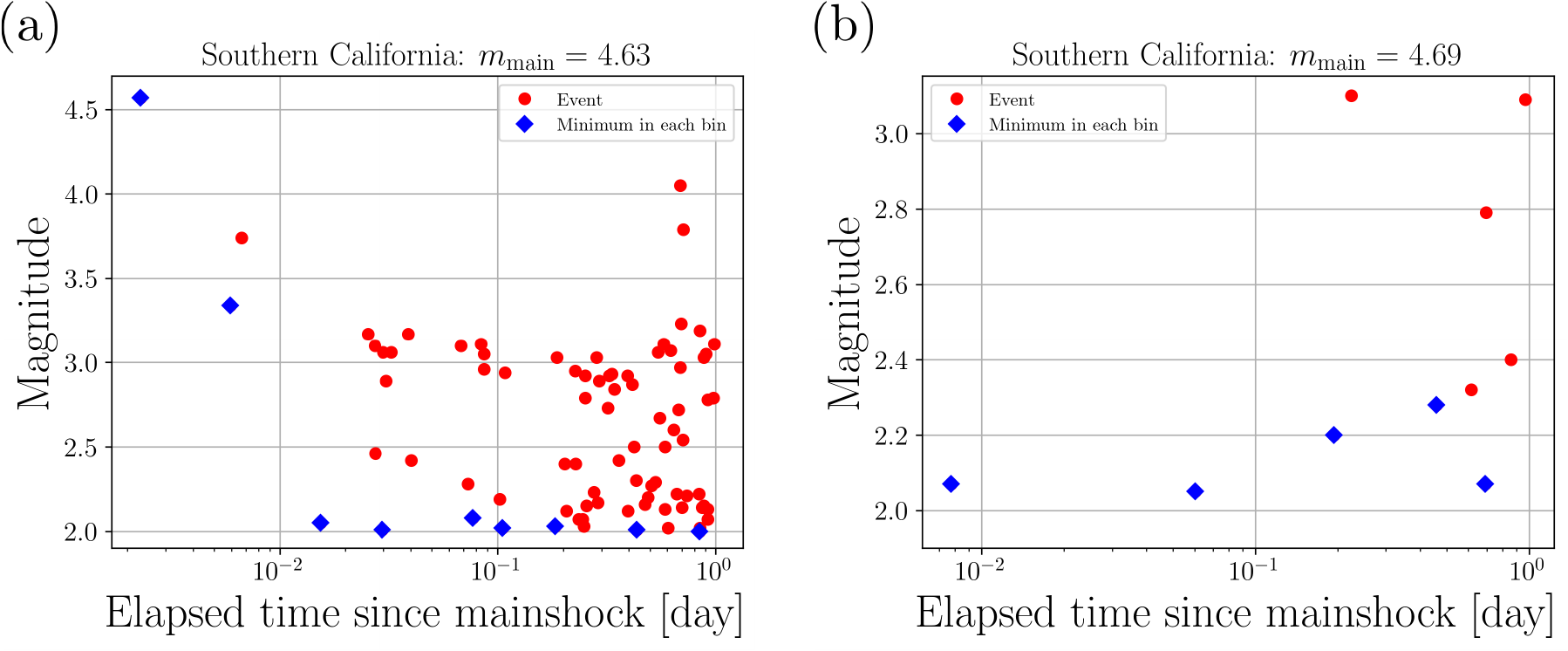}
\caption{For SC, the minimum magnitude in each time bin as a function of time elapsed from mainshock.}
\label{fig:SC_bin}
\end{center}
\end{figure}

{\it Southern California}: 
In the main text, we define mainshocks as events with $m \ge 6$, and observe that $m_{\rm cut}$ is estimated by the empirical equation~(\ref{eq:time_dependent_mc}) with $B \simeq 0.75$. Here we consider more mainshocks with $m \ge 5$ to ensure stricter exclusion of STAI and adopt a stricter criterion with $B = 0.7$ to exclude longer time intervals. In addition, we check if the minimum magnitude in each time bin is described by Eq.~(\ref{eq:time_dependent_mc}) for some events with $4 \le m < 5$. The examples are shown in Fig.~\ref{fig:SC_bin}. For most events with $4 \le m < 5$, we do not observe apparent time-dependence in the minimum magnitude. Therefore, we judge that there are no significant STAI for mainshocks with $4 \le m < 5$ in the SC catalog.

\begin{figure}[H]
\begin{center}
\includegraphics[width=0.7\columnwidth]{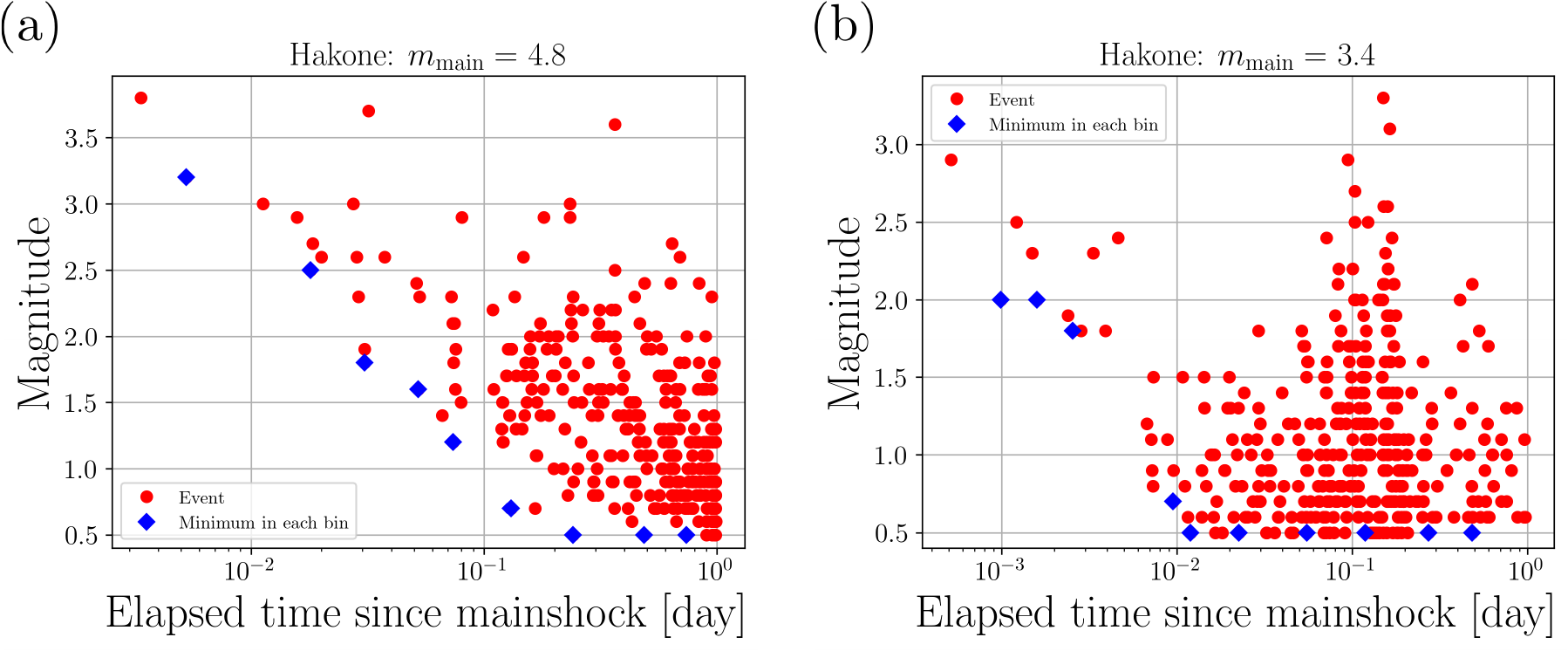}
\caption{For Hakone, the minimum magnitude in each time bin as a function of time elapsed from mainshock.}
\label{fig:Hakone_bin}
\end{center}
\end{figure}

{\it Hakone}: 
We regard an event as a mainshock if the magnitude is $m \ge 3$. We then find the time-dependent cutoff magnitude in  periods after the events of $m \ge 3$ such as shown in Fig.~\ref{fig:Hakone_bin}. These periods are thus excluded from the analyses using $m_{\rm cut}  = m_{\rm main} - 4.0 - 1.3\log_{10} t$.

\begin{figure}[H]
\begin{center}
\includegraphics[width=0.7\columnwidth]{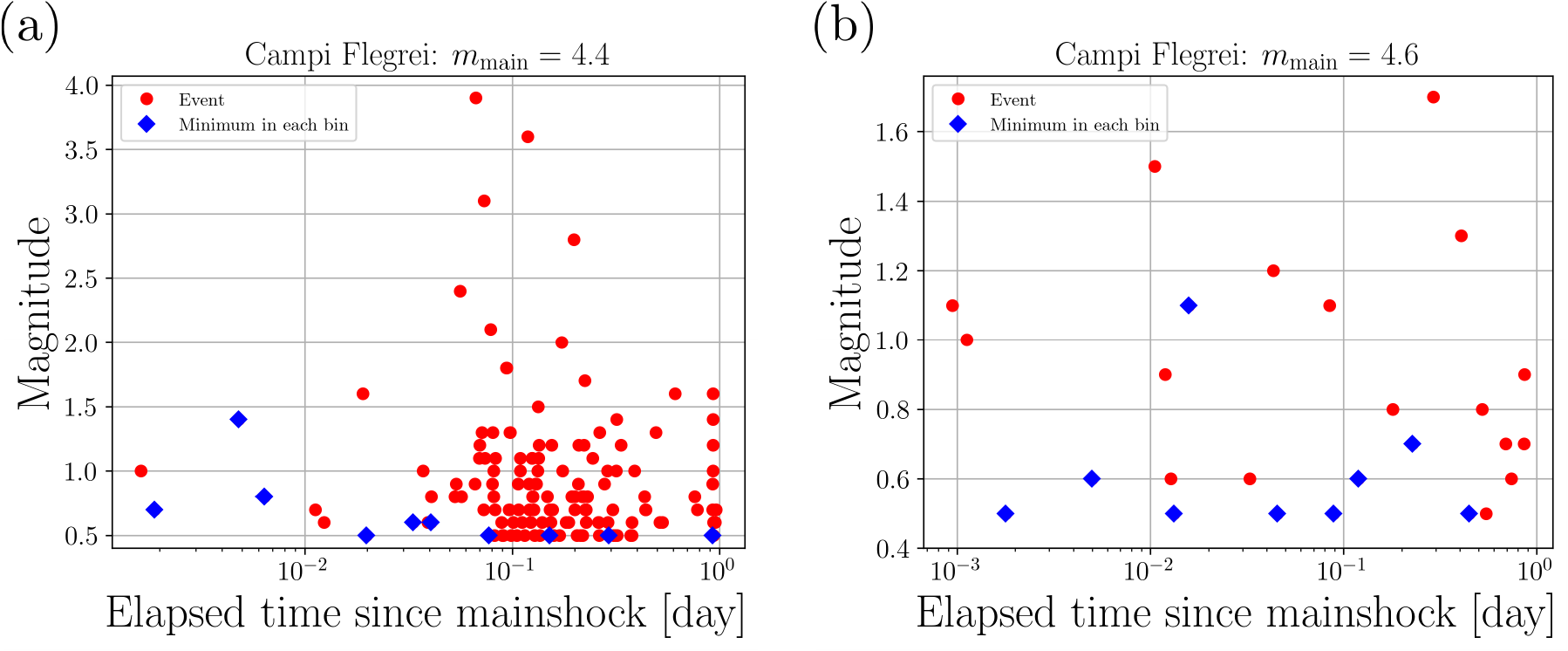}
\caption{For CF, the minimum magnitude in each time bin as a function of time elapsed from mainshock.}
\label{fig:CF_bin}
\end{center}
\end{figure}

{\it Campi Flegrei and Wakayama}: 
There are $9$ events with $m \ge 4.0$ in the CF catalog. As shown in Fig.~\ref{fig:CF_bin}, we do not see obvious time-dependence in minimum magnitude in the first $24$ hours after each $m\ge 4.0$ event. Therefore, we can judge that the CF catalog does not have significant STAI. Similarly, we do not see any STAI for Wakayama. Therefore, the analysis and the conclusion on Campi Flegrei and Wakayama are not affected by the stricter criterion.

\begin{figure}[H]
\begin{center}
\includegraphics[width=0.8\columnwidth]{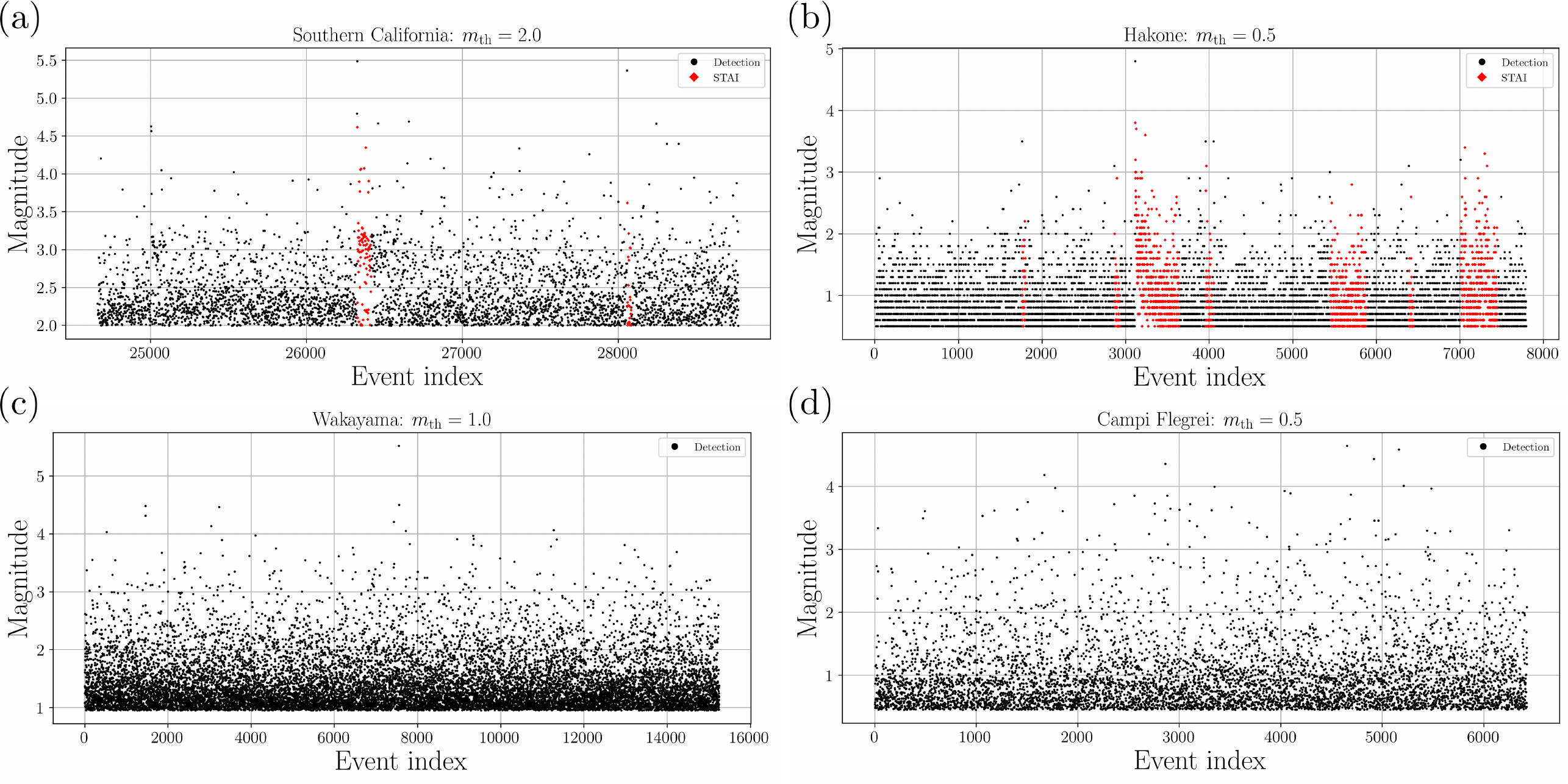}
\caption{Taroni (2024)-type plot (magnitude versus event index) for (a) SC, (b) Hakone, (c) Wakayama, and (d) CF. For SC, only a small fraction of the entire period is shown, in which incompleteness due to events with $m \ge 5$ exists. Red diamond symbols in (a) and (b) may be affected by incompleteness and are disregarded in the following analyses on conditional $b$-values shown in Fig. \ref{fig:b_STAI}.}
\label{fig:Taroni}
\end{center}
\end{figure}

The seismicity can be more clearly visible by plotting magnitudes with the event-index \cite{Taroni2024_SM}, which is shown in Fig.~\ref{fig:Taroni}. The STAI periods excluded based on the criterion explained above are shown in red in Fig.~\ref{fig:Taroni}. Note that, due to the finite resolution in magnitude, many smaller events may overlap in the plot. To avoid such overlap, small random noise is added to the magnitude of each event. This improves the visibility of smaller events \cite{Zhuang2017}. The noises are uniformly distributed in $(-0.005, 0.005)$ for the SC catalog, which has a $0.01$-unit magnitude resolution. Similarly, the noise range is chosen as $(-0.05, 0.05)$ for the other regions, which have a $0.1$-unit magnitude resolution.

\begin{figure}[H]
\begin{center} 
\includegraphics[width=1.0\columnwidth]{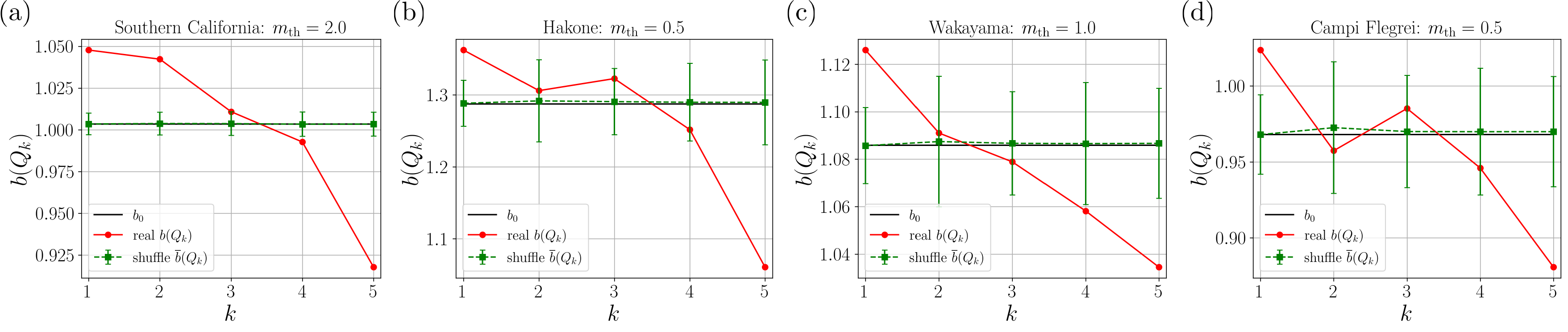}
\caption{The conditional $b$-value for the (a) SC, (b) Hakone, (c) Wakayama, and (d) CF after applying stricter corrections for incompleteness. The mean and standard deviation computed from $1{,}000$ shuffled catalogs are denoted by $\overline{b}(Q_k)$ and $\sigma_b(Q_k)$, respectively, and error bars represent $\sigma_b(Q_k)$.}
\label{fig:b_STAI}   
\end{center}
\end{figure}

After excluding the periods of STAI, we recalculate the conditional $b$-values, $b(Q_k)$. Figure~\ref{fig:b_STAI} shows that significant deviations of the conditional $b$-value $b(Q_k)$ from both $b_0$ and $\overline{b}(Q_k)$ remain in all for catalogs, even after excluding additional STAI periods. This result provides further support for the existence of magnitude clustering.

We wish to remark that the present criterion is not unique, and another criterion (if any) could identify STAI in some different periods. Nevertheless, given that there are no better quantitative measures for detecting STAI (to the best of our knowledge), the analysis above could be a rational measure that we can take.

\end{document}